\documentclass[%
 reprint,
 superscriptaddress,
 amsmath,amssymb,
 aps,
 prb,
]{revtex4-2}

\usepackage{graphicx}
\usepackage{dcolumn}
\usepackage{bm}
\usepackage{hyperref}
\usepackage{braket}
\usepackage{tikz}
\usetikzlibrary{arrows.meta, calc, positioning, decorations.pathmorphing, backgrounds, shapes.geometric}

\begin{document}

\preprint{APS/123-QED}

\title{Spatiotemporal dynamics and chiral wavefront of local out-of-time-ordered correlators in discrete-time quantum walks}

\author{Kaiyuan Cao}
 \email{kycao@yzu.edu.cn}
\affiliation{College of Physics Science and Technology, Yangzhou University, Yangzhou 225009, People's Republic of China}

\author{Jian Wang}
 \email{phcwj@hotmail.com}
\affiliation{College of Physics Science and Technology, Yangzhou University, Yangzhou 225009, People's Republic of China}

\date{\today}

\begin{abstract}
    We study the spatiotemporal dynamics of out-of-time-ordered correlators (OTOCs) in one-dimensional discrete-time quantum walks (DTQWs). Focusing on a local phase-flip perturbation, we show that the four-point correlator can be evaluated exactly from forward-evolved single-particle probabilities without backward time evolution. Inside the ballistic light cone, the genuine four point interference decays as $\sim t^{-2}$, leaving an $\sim t^{-1}$ bulk decay governed by single-particle dispersion. At the light-cone boundary, the signal forms an Airy caustic that broadens as $t^{1/3}$ and decays as $t^{-2/3}$. In addition, an initial coin state with transverse polarization breaks spatial reflection symmetry, yielding a chiral wavefront with an asymmetry ratio $(1+\sin{\theta})/(1-\sin{\theta})$. Beyond providing an exact spatiotemporal benchmark to distinguish genuine scrambling from coherent dispersion, our findings eliminate the long-standing need for backward time evolution, making out-of-time-ordered dynamics directly accessible in contemporary quantum-walk platforms. 
\end{abstract}

\maketitle

\section{Introduction}
\label{sec:intro}

Understanding how local perturbations propagate across discrete lattice geometries is central to non-equilibrium quantum physics. A primary diagnostic of such operator spreading is the out-of-time-ordered correlator (OTOC), originally introduced to describe quasi-classical electron scattering in the disordered superconductivity \cite{Larkin1969sjetp}. Later the OTOC gained renewed prominence in high-energy physics as a sharp probe of fast quantum scrambling in black holes \cite{Shenker2014jhep, Brown2016prd, Cotler2017jhep} and holographic quantum matter \cite{Maldacena2016jhep, Brown2016prl, Jensen2016prl}. Over the past decades, its scope has broadened into a foundational concept in condensed matter and quantum information science, serving as a universal benchmark to quantify operator growth, the delocalization of local information, and many-body quantum chaos \cite{Roberts2015jhep, Swingle2018np, Xu2024prxq}. This conceptual evolution has spurred extensive experimental efforts to measures OTOCs across diverse synthetic platforms, including superconducting processors \cite{Mi2021s, Braumuller2022np}, trapped-ion simulators \cite{Garttner2017np}, and nuclear magnetic resonance architectures \cite{Li2017prx}. In generic one-dimensional chaotic many-body lattices, local operators expand with a ballistic light cone governed by Lieb-Robinson bounds \cite{Lieb1972cmp}, featuring a diffusively broadening wavefront ($\propto t^{1/2}$) behind which the commutator saturates to a persistent non-zero value as information is scrambled into non-local degrees of freedom \cite{Nahum2018prx, von2018prx, Khemani2018prb}. However, ballistic propagation is not unique to quantum chaos. In non-interaction or integrable systems, single-particle dispersion similarly generates a sharp causal front, but with an Airy-scaled wavefront ($\propto t^{1/3}$) and power-law decay in the light-cone bulk \cite{Dora2017prl, Lin2018prb, Xu2019np, Riddell2023prb}. Delineating the exact spacetime profiles of OTOCs in solvable models is therefore essential for correctly interpreting operator-spreading signals in finite-time quantum simulations and distinguishing many-body scrambling from coherent single-particle propagation.

Discrete-time quantum walks (DTQWs) \cite{Aharonov1993, Kempe2003, VenegasAndraca2012} provide a simple Floquet setting in which operator propagation can be studied in real space. Their two-band quasienergy dispersion is analytically tractable \cite{Ambainis2001, Kitagawa2010}, and quantum walks have been implemented in photonic \cite{Schreiber2010, Broome2010}, cold-atom \cite{Karski2009}, trapped-ion \cite{Zahringer2010}, and superconducting \cite{Yan2019} systems. These features make it possible to follow coherent wave-packet dynamics step by step. Omanakuttan and Lakshminarayan \cite{Omanakuttan2019} initiated the study of OTOCs in DTQWs, focusing on spatially global trace correlators rather than their position-resolved profiles. Such global quantities do not show where the OTOC grows, and therefore cannot resolve the structure of the propagation front, the decay inside the light cone, or left–right asymmetries associated with the initial coin state. Measuring OTOCs also commonly involves either backward time evolution or ancilla-assisted interferometry \cite{Swingle2016, Garttner2017, Li2017}. In a multi-step walk, implementing the inverse evolution requires reversing the shift and applying the inverse coin operation at each step, making the protocol more susceptible to accumulated control and phase errors. An analytical description of the site-resolved OTOC, together with a measurement protocol that avoids backward evolution, is therefore needed to characterize operator propagation in DTQWs.

In this work, we resolve these questions by establishing an exact spatiotemporal theory of the site-resolved OTOC in one-dimensional coined DTQWs under local Pauli perturbations. Working in the real-space propagator representation, we decompose the four-point correlator without approximation into forward-evolved arrival probabilities and inter-trajectory coherence, and further show via lattice symmetry that both contributions reduce entirely to standard single-particle density distributions. This exact mapping reveals a rich spatiotemporal hierarchy: whereas the two components cancel identically in the non-mixing coin limits ($\theta = 0, \pi/2$) and interfere strongly at early times, dispersive wave-packet dilution for $0 < \theta < \pi/2$ suppresses genuine four-point echo terms as $\mathcal{O}(t^{-2})$, leaving a leading $\mathcal{O}(t^{-1})$ algebraic decay inside the light cone. Near the tunable ballistic horizon $v_B(\theta) = \cos\theta$ \cite{Grimmett2004}, coalescing stationary-phase saddles \cite{Chester1957} govern a uniform transition from interior oscillations to evanescent exteriors through a squared-Airy ($\mathrm{Ai}^2$) caustic that broadens as $t^{1/3}$ and decays as $t^{-2/3}$, analytically predicting a systematic $\mathcal{O}(t^{-2/3})$ finite-time lag in the apparent front velocity. Moreover, transverse initial coin polarization breaks spatial parity even under reflection-symmetric evolution, locking counterpropagating wavefront intensities to the chiral ratio $(1 + \sin\theta)/(1 - \sin\theta)$. Expressing the full four-point correlator solely through forward-evolved site densities directly yields an error-resilient, time-reversal-free measurement protocol applicable across contemporary quantum-walk platforms.

\section{Discrete-time coined quantum walk}
\label{sec:model}

We consider a discrete-time coined quantum walk \cite{Aharonov1993,Ambainis2001} on a one-dimensional ring of $N$ sites with periodic boundary conditions. The Hilbert space $\mathcal{H} = \mathcal{H}_c \otimes \mathcal{H}_w$ consists of a two-dimensional coin space $\mathcal{H}_c$ spanned by $\{\ket{0}_c, \ket{1}_c\}$ and an $N$-dimensional walker space $\mathcal{H}_w$ spanned by $\{\ket{n}_w\}$ ($n = 0, 1, \dots, N-1$). Site indices are taken modulo $N$; prior to boundary wrap-around ($t < N/2$), sites near the origin $n = 0$ can be equivalently labeled by signed displacements $x \in \{-t, \dots, t\}$.

Each discrete time step is generated by the unitary Floquet operator
\begin{equation}
    U(\theta) = S(\widetilde{U}_\theta \otimes I_N),
\label{eq:U_step}
\end{equation}
where $I_N$ is the identity on $\mathcal{H}_w$ (and $I_c$ will denote the identity on $\mathcal{H}_c$). Acting from right to left, each step first rotates the coin state with $\widetilde{U}_\theta$ and then applies the conditional shift
\begin{equation}
    S = \ket{0}\bra{0}_c \otimes \mathcal{U} + \ket{1}\bra{1}_c \otimes \mathcal{U}^\dagger,
\label{eq:shift_op}
\end{equation}
where $\mathcal{U}\ket{n}_w = \ket{(n+1)\bmod N}_w$ and $\mathcal{U}^\dagger\ket{n}_w = \ket{(n-1)\bmod N}_w$ translate the walker by one site to the right and left, respectively. We take a reflection-type coin ($\widetilde{U}_\theta^2 = I_c$) parameterized by $\theta \in [0, \pi/2]$:
\begin{equation}
    \widetilde{U}_\theta = \begin{pmatrix} \cos\theta & \sin\theta \\ \sin\theta & -\cos\theta \end{pmatrix} = \cos\theta \, \hat{Z}_c + \sin\theta \, \hat{X}_c,
\label{eq:coin_op}
\end{equation}
with $\hat{X}_c, \hat{Y}_c, \hat{Z}_c$ denoting the Pauli operators on $\mathcal{H}_c$. Here $\theta = \pi/4$ corresponds to the balanced Hadamard coin, whereas $\theta = 0$ decouples the two coin components into opposite deterministic shifts. After $t$ steps, an initial state $\ket{\psi_0}$ evolves to $\ket{\psi(t)} = U^t(\theta)\ket{\psi_0}$.

Because $U(\theta)$ is translationally invariant, it is convenient to work in the orthonormal quasi-momentum basis \cite{Nayak2000,Ambainis2001}
\begin{equation}
    \ket{\tilde{k}}_w = \frac{1}{\sqrt{N}} \sum_{n=0}^{N-1} e^{i q_k n} \ket{n}_w, \qquad q_k = \frac{2\pi k}{N},
\label{eq:fourier_basis}
\end{equation}
with $k = 0, 1, \dots, N-1$ (or equivalently $q_k \in (-\pi, \pi]$). In this basis, the translation operators are diagonal, $\mathcal{U}\ket{\tilde{k}}_w = e^{-i q_k}\ket{\tilde{k}}_w$ and $\mathcal{U}^\dagger\ket{\tilde{k}}_w = e^{i q_k}\ket{\tilde{k}}_w$. Consequently, $U(\theta)$ decomposes into a direct sum of decoupled $2 \times 2$ Floquet blocks, $U(\theta) = \bigoplus_{k=0}^{N-1} U_k(\theta)$, where each momentum block acts on $\mathcal{H}_c$ as
\begin{equation}
    U_k(\theta) = \begin{pmatrix} e^{-i q_k}\cos\theta & e^{-i q_k}\sin\theta \\ e^{i q_k}\sin\theta & -e^{i q_k}\cos\theta \end{pmatrix}.
\label{eq:Uk_block}
\end{equation}

To diagonalize $U_k(\theta)$, we note that $\det U_k(\theta) = -1$ and $\operatorname{Tr} U_k(\theta) = -2i\cos\theta \sin q_k$. Introducing the quasi-energy angle $\alpha_k \in [-\pi/2, \pi/2]$ via \cite{Kitagawa2010,Asboth2012}
\begin{equation}
    \sin\alpha_k = \cos\theta \sin q_k, \qquad \cos\alpha_k = \sqrt{1 - \cos^2\theta \sin^2 q_k} \ge 0,
\label{eq:alpha_def}
\end{equation}
the eigenvalues of $U_k(\theta)$ take the form $\lambda_k^+ = e^{-i\alpha_k}$ and $\lambda_k^- = -e^{i\alpha_k}$, separated by an additional $\pi$ phase offset. For $\theta \in (0, \pi/2]$, $\cos\alpha_k \ge \sin\theta > 0$ throughout the Brillouin zone, so we can define the traceless involutory Hermitian matrix ($\hat{h}_k^2 = I_c$)
\begin{equation}
    \hat{h}_k = \frac{1}{\cos\alpha_k} \begin{pmatrix} \cos\theta\cos q_k & e^{-i q_k}\sin\theta \\ e^{i q_k}\sin\theta & -\cos\theta\cos q_k \end{pmatrix}.
\label{eq:hk_def}
\end{equation}
The operators $P_k^\pm = (I_c \pm \hat{h}_k)/2$ form the orthogonal eigenprojectors onto the $\lambda_k^\pm$ subspaces, yielding the closed-form $t$-step propagator ($t \in \mathbb{Z}$; see Appendix~\ref{app:spectral_decomp} for details):
\begin{equation}
    U_k^t(\theta) = e^{-i\alpha_k t} \left(\frac{I_c + \hat{h}_k}{2}\right) + (-1)^t e^{i\alpha_k t} \left(\frac{I_c - \hat{h}_k}{2}\right).
\label{eq:Ukt_closed}
\end{equation}
At the $\theta = 0$ endpoint, $\cos\alpha_k$ vanishes at $q_k = \pm \pi/2$, but $U_k(0) = \mathrm{diag}(e^{-i q_k}, -e^{i q_k})$ is already diagonal in the coin basis and can be raised to the $t$-th power directly without Eq.~\eqref{eq:hk_def}.

\section{Real-space propagator and local OTOC decomposition}
\label{sec:propagator_otoc}

\begin{figure*}
    \centering
    \includegraphics[width=1\linewidth]{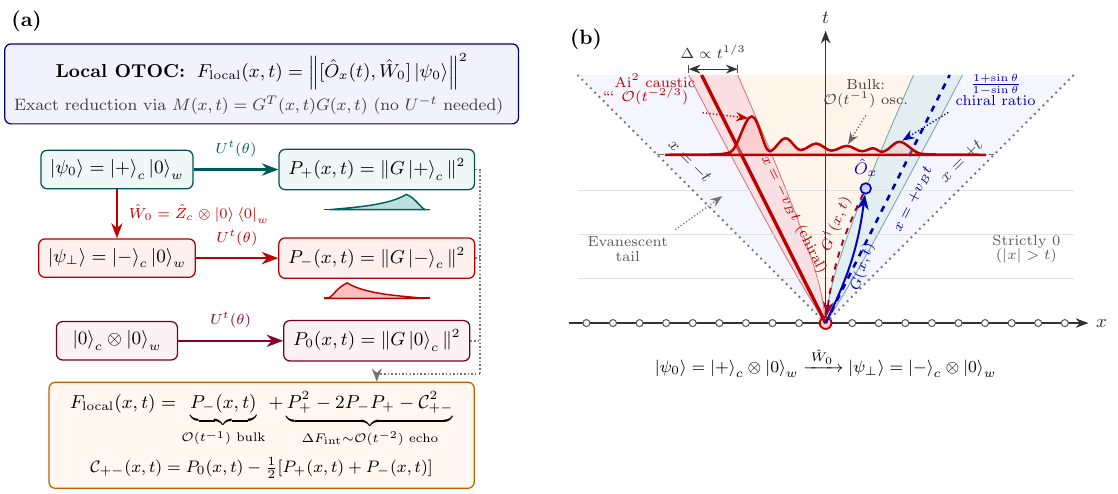}
    \caption{Schematic illustration of local perturbation spreading and exact OTOC decomposition in a 1D discrete-time coined quantum walk. (a) Exact time-reversal-free reconstruction: $F_{\mathrm{local}}(x, t)$ reduces without approximation to three forward-evolved single-particle densities $P_+(x, t)$, $P_-(x, t)$, and $P_0(x, t)$, eliminating backward evolution $U^{-t}(\theta)$ while exposing the $\sim t^{-1}$ vs.\ $\sim t^{-2}$ long-time hierarchy. (b) Spatiotemporal evolution of $F_{\mathrm{local}}(x, t)$ following a site-local coin phase flip $\hat{W}_0$ at $(x=0, t=0)$. The Heisenberg-picture probe $\hat{O}_x(t)$ connects to the origin via the real-space forward and backward propagators $G(x, t)$ and $G^\dagger(x, t)$. Outside the strict lattice causal horizon $|x| > t$ (dotted lines), $F_{\mathrm{local}} \equiv 0$; between $|x|=t$ and the ballistic light cone $|x| = v_B t$ ($v_B = \cos\theta$), the signal decays evanescently. Along $x = \pm v_B t$, coalescing dispersion saddles form $\mathrm{Ai}^2$ caustics of width $\Delta(t) \propto t^{1/3}$ and peak scaling $\sim t^{-2/3}$, separating from the $\sim t^{-1}$ oscillatory bulk. Transverse coin polarization breaks spatial parity, skewing the counterpropagating wavefronts by the chiral ratio $(1+\sin\theta)/(1-\sin\theta)$. }
    \label{fig:fig0_schematic}
\end{figure*}

To resolve the spatial spreading of local perturbations rather than the global trace correlators studied in Ref.~\cite{Omanakuttan2019}, we introduce a state-dependent local OTOC [Fig.~\ref{fig:fig0_schematic}~(a)]. Throughout the real-space analysis on the $N$-site ring, positions relative to the origin are labeled by signed displacements $x \in \mathcal{X}_N \equiv \{-\lfloor(N-1)/2\rfloor, \dots, \lfloor N/2\rfloor\}$ modulo $N$. We initialize the walker at $x = 0$ in the balanced coin state
\begin{equation}
    \ket{\psi_0} = \ket{+}_c \otimes \ket{0}_w, \quad \ket{\pm}_c = \frac{1}{\sqrt{2}}\left(\ket{0}_c \pm \ket{1}_c\right),
\label{eq:psi0_def}
\end{equation}
and apply a site-local phase-flip perturbation at $t = 0$,
\begin{equation}
    \hat{W}_0 = \hat{Z}_c \otimes \ket{0}\bra{0}_w,
\label{eq:W0_def}
\end{equation}
which maps $\ket{\psi_0}$ to the orthogonal state $\ket{\psi_\perp} \equiv \hat{W}_0\ket{\psi_0} = \ket{-}_c \otimes \ket{0}_w$. Probing the effect of this perturbation at site $x$ and discrete step $t \ge 0$ with the position projector
\begin{equation}
    \hat{O}_x = I_c \otimes \ket{x}\bra{x}_w,
\label{eq:Ox_def}
\end{equation}
where $\hat{O}_x(t) = U^{-t}(\theta) \hat{O}_x U^t(\theta)$, we define the local OTOC as
\begin{equation}
    \begin{split}
        F_{\mathrm{local}}(x, t) &= \bra{\psi_0} [\hat{O}_x(t), \hat{W}_0]^\dagger [\hat{O}_x(t), \hat{W}_0] \ket{\psi_0} \\
        &= \left\| [\hat{O}_x(t), \hat{W}_0]\ket{\psi_0} \right\|^2.
    \end{split}
\label{eq:Flocal_def}
\end{equation}

Unlike global unitary operators in standard OTOCs, $\hat{O}_x(t)$ is an orthogonal projector [$\hat{O}_x^2(t) = \hat{O}_x(t)$] and $\hat{W}_0$ is a site-projected Hermitian reflection satisfying $\hat{W}_0^2 = I_c \otimes \ket{0}\bra{0}_w \equiv \hat{\Pi}_0$. Expanding Eq.~\eqref{eq:Flocal_def} with these identities gives
\begin{equation}
    \begin{split}
        F_{\mathrm{local}}(x, t) &= \bra{\psi_\perp} \hat{O}_x(t) \ket{\psi_\perp} + \bra{\psi_0} \hat{O}_x(t) \hat{\Pi}_0 \hat{O}_x(t) \ket{\psi_0} \\
        &\quad - 2\,\mathrm{Re} \bra{\psi_\perp} \hat{O}_x(t) \hat{W}_0 \hat{O}_x(t) \ket{\psi_0}.
    \end{split}
\label{eq:Flocal_three_terms}
\end{equation}
The three terms correspond to the arrival probability starting from $\ket{\psi_\perp}$, the return probability to the origin subspace $\hat{\Pi}_0$ conditioned on visiting site $x$ at time $t$, and the interference between the perturbed and unperturbed branches.

Because local spatial projectors couple all momentum sectors, we express Eq.~\eqref{eq:Flocal_three_terms} in terms of the $2 \times 2$ coin-space real-space propagator $G(x, t) \equiv \bra{x}_w U^t(\theta) \ket{0}_w$. Transforming the block-diagonal propagator $U^t(\theta) = \bigoplus_{k=0}^{N-1} U_k^t(\theta)$ back to the position basis via Eq.~\eqref{eq:fourier_basis} yields
\begin{equation}
    G(x, t) = \frac{1}{N} \sum_{k=0}^{N-1} e^{i q_k x} U_k^t(\theta),
\label{eq:Gxt_fourier}
\end{equation}
where $U_k^t(\theta)$ is given by Eq.~\eqref{eq:Ukt_closed} for $\theta \in (0, \pi/2]$ and by direct powers of $U_k(0)$ at $\theta = 0$. The backward amplitude is $\bra{0}_w U^{-t}(\theta)\ket{x}_w = G^\dagger(x, t)$. Since $S$ and $\widetilde{U}_\theta$ are real in the computational basis, $G(x, t) \in \mathbb{R}^{2\times 2}$ is real, so $G^\dagger(x, t) = G^T(x, t)$. Prior to boundary wrap-around ($t < N/2$), the nearest-neighbor shift enforces both the causal bound $G(x, t) = 0$ for $|x| > t$ and the bipartite parity condition $G(x, t) = 0$ for odd $x + t$.

Introducing the real symmetric positive-semidefinite matrix
\begin{equation}
    M(x, t) \equiv G^\dagger(x, t) G(x, t) = G^T(x, t) G(x, t),
\label{eq:Mxt_def}
\end{equation}
which satisfies $\sum_{x \in \mathcal{X}_N} M(x, t) = I_c$, each term in Eq.~\eqref{eq:Flocal_three_terms} reduces to matrix elements of $M(x, t)$ on $\mathcal{H}_c$. Defining the arrival probabilities $P_\pm(x, t)$ and the real cross-element $\mathcal{C}_{+-}(x, t)$ as
\begin{equation}
    P_\pm(x, t) \equiv \bra{\pm}_c M(x, t) \ket{\pm}_c = \left\| G(x, t)\ket{\pm}_c \right\|^2,
\label{eq:Ppm_def}
\end{equation}
\begin{equation}
    \mathcal{C}_{+-}(x, t) \equiv \bra{-}_c M(x, t) \ket{+}_c,
\label{eq:Cpm_def}
\end{equation}
and inserting the coin-space resolution of the identity $I_c = \ket{+}\bra{+}_c + \ket{-}\bra{-}_c$ together with $\hat{Z}_c = \ket{+}\bra{-}_c + \ket{-}\bra{+}_c$ yields $\bra{+}_c M^2 \ket{+}_c = P_+^2 + \mathcal{C}_{+-}^2$ and $\bra{-}_c M \hat{Z}_c M \ket{+}_c = P_- P_+ + \mathcal{C}_{+-}^2$ (see Appendix~\ref{app:otoc_decomp}). Combining the three terms in Eq.~\eqref{eq:Flocal_three_terms} gives the exact scalar form
\begin{equation}
    \begin{split}
        F_{\mathrm{local}}(x, t) & = P_-(x, t) + P_+^2(x, t) \\
        & - 2 P_-(x, t) P_+(x, t)  - \mathcal{C}_{+-}^2(x, t),
    \end{split}
\label{eq:Flocal_scalar_exact}
\end{equation}
valid for any $N$, $\theta$, and $t \ge 0$.

Furthermore, because $M(x, t)$ is real symmetric ($M_{01} = M_{10}$), expanding Eq.~\eqref{eq:Cpm_def} in the computational basis eliminates the off-diagonal terms:
\begin{equation}
    \begin{split}
        \mathcal{C}_{+-}(x, t) & = \frac{1}{2}\left[P_0(x, t) - P_1(x, t)\right] \\ 
        &= P_0(x, t) - \frac{1}{2}\left[P_+(x, t) + P_-(x, t)\right],
    \end{split}
\label{eq:Cpm_densities}
\end{equation}
where $P_s(x, t) \equiv \|G(x, t)\ket{s}_c\|^2$ ($s \in \{0, 1\}$) is the site density evolved forward from $\ket{s}_c \otimes \ket{0}_w$ and we used $P_0 + P_1 = \operatorname{Tr} M = P_+ + P_-$. As illustrated in Fig.~\ref{fig:fig0_schematic}~(a), Eq.~\eqref{eq:Flocal_scalar_exact} can therefore be reconstructed entirely from three forward-evolved single-particle site densities—$P_+(x, t)$, $P_-(x, t)$, and $P_0(x, t)$—without implementing backward time evolution~\cite{Swingle2016,Garttner2017}.

\section{Spatiotemporal Dynamics}
\label{sec:spatiotemporal_dynamics}

\begin{figure}
    \centering
    \includegraphics[width=0.96\linewidth]{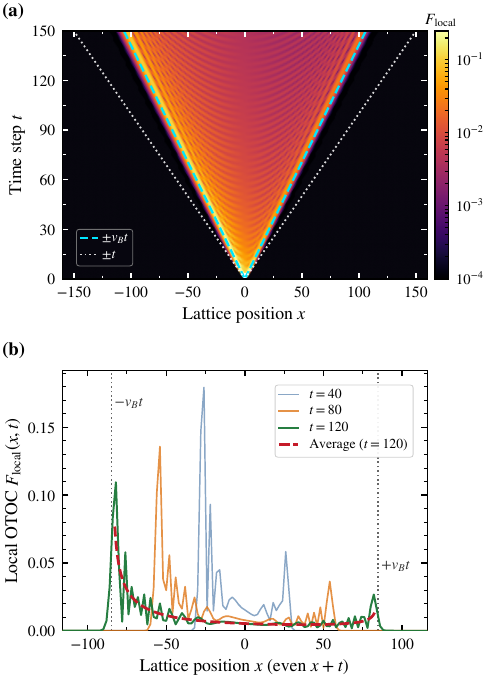}
    \caption{Spatiotemporal light-cone structure and chiral asymmetry of the local OTOC $F_{\mathrm{local}}(x, t)$ for the standard Hadamard quantum walk ($\theta = \pi/4$) on a ring of $N = 401$ sites with the initial state $\ket{\psi_0} = \ket{+}_c \otimes \ket{0}_w$. (a) Space-time density plot of $F_{\mathrm{local}}(x, t)$ (on a logarithmic color scale) up to $t_{\max} = 150$. The cyan dashed lines indicate the theoretical ballistic light-cone boundaries $x = \pm v_B t$ set by $v_B = \cos(\pi/4) = 1/\sqrt{2} \approx 0.7071$, while the white dotted lines mark the strict lattice causal horizon $x = \pm t$. (b) Spatial profiles of $F_{\mathrm{local}}(x, t)$ evaluated at even $x + t$ sites for $t = 40$ (blue), $t = 80$ (orange), and $t = 120$ (green). The red dashed curve represents the parameter-free stationary-phase envelope $\overline{F_{\mathrm{local}}}(x, t)$ at $t = 120$, capturing both the $\mathcal{O}(t^{-1})$ interior decay and the chiral enhancement near $x = -v_B t$ relative to $x = +v_B t$ (vertical gray dotted lines).}
    \label{fig:fig1_lightcone}
\end{figure}

\begin{figure}
    \centering
    \includegraphics[width=0.95\linewidth]{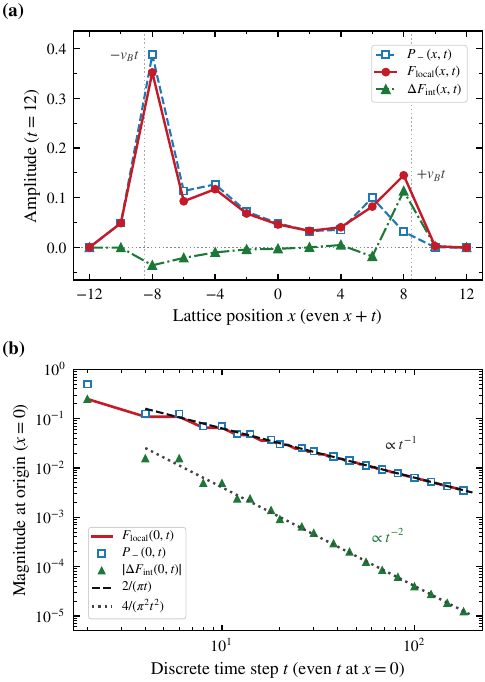}
    \caption{Quantitative decomposition of $F_{\mathrm{local}}(x, t)$ into the leading perturbed-walk probability $P_-(x, t)$ and the four-point interference term $\Delta F_{\mathrm{int}}(x, t)$ [Eq.~\eqref{eq:Flocal_split_Delta}] for $\theta = \pi/4$ ($N = 401$). (a) Short-time spatial profiles at $t = 12$ (even $x + t$ sites), comparing $F_{\mathrm{local}}(x, t)$ (red circles), $P_-(x, t)$ (blue squares), and $\Delta F_{\mathrm{int}}(x, t)$ (green triangles). (b) Log-log decay at the origin ($x = 0$) versus even time steps $t \in [2, 180]$. The black dashed and gray dotted lines show the parameter-free predictions $2/(\pi t) \propto t^{-1}$ and $4/(\pi^2 t^2) \propto t^{-2}$ [Eq.~\eqref{eq:Pminus_origin_asy}].}
    \label{fig:fig2_hierarchy}
\end{figure}

Based on the exact scalar decomposition~\eqref{eq:Flocal_scalar_exact}, we now establish the spatiotemporal profile of $F_{\mathrm{local}}(x, t)$ by combining analytical asymptotics with exact finite-ring numerical simulations. The overarching physical picture for generic dispersive coin angles $0 < \theta < \pi/2$ is summarized in Fig.~\ref{fig:fig0_schematic}. 
Fig.~\ref{fig:fig0_schematic}~(a) illustrates how reconstructing $F_{\mathrm{local}}(x, t)$ without backward time evolution $U^{-t}(\theta)$ from three forward position distributions—$P_+(x, t)$, $P_-(x, t)$, and $P_0(x, t)$—cleanly separates the leading perturbed arrival probability $P_-(x, t)$ from quadratic four-point interference, exposing their $\mathcal{O}(t^{-1})$ versus $\mathcal{O}(t^{-2})$ long-time hierarchy in the interior bulk.
More specifically, as illustrated in Fig.~\ref{fig:fig0_schematic}~(b), on the accessible even-$(x+t)$ sublattice, a site-local coin phase flip $\hat{W}_0$ at $(x=0, t=0)$ partitions space-time into four distinct regimes: $F_{\mathrm{local}}(x, t)$ vanishes identically outside the strict lattice causal horizon ($|x| > t$), concentrates around the ballistic light cone $x = \pm v_B t$ [$v_B(\theta) = \cos\theta$] into $\mathrm{Ai}^2$ fold caustics of width $\Delta(t) \propto t^{1/3}$ and peak height $\mathcal{O}(t^{-2/3})$, decays evanescently across the supersonic zone $v_B t + \mathcal{O}(t^{1/3}) < |x| \le t$, and settles into an $\mathcal{O}(t^{-1})$ oscillatory interior bulk ($|x| < v_B t - \mathcal{O}(t^{1/3})$). Moreover, the initial transverse coin polarization ($\ket{+}_c$) skews the counterpropagating fronts, yielding an asymptotic left-to-right envelope ratio of $(1 + \sin\theta)/(1 - \sin\theta)$ as $|x|/t \to v_B^-$.  
Throughout our numerical simulations (Figs.~\ref{fig:fig1_lightcone}--\ref{fig:fig4_coin_tuning}), we enforce $t_{\max} < N/2$ so that the strict causal cones ($|x| \le t$) never meet across the periodic boundary, guaranteeing exact agreement with the infinite lattice. Below, we first benchmark the non-dispersive marginal limits ($\theta = 0, \pi/2$) before analyzing each dispersive regime and its coin-angle tunability in detail.

At the non-dispersive endpoints $\theta = 0$ and $\theta = \pi/2$, global trace correlators exhibit dispersionless translation or periodic revivals~\cite{Omanakuttan2019}, whereas our site-resolved local OTOC vanishes identically across all space and time for any ring size $N$ (Appendix~\ref{app:marginal_proofs}):
\begin{equation}
    F_{\mathrm{local}}^{\theta=0}(x, t) = F_{\mathrm{local}}^{\theta=\pi/2}(x, t) = 0 \qquad (\forall x, t).
\label{eq:Flocal_marginal}
\end{equation}
Physically, at $\theta = 0$ ($\widetilde{U}_0 = \hat{Z}_c$), the walk decouples into two counterpropagating branches ($v = \pm 1$) that preserve the computational coin basis; hence $\hat{O}_x(t)$ remains diagonal in coin space and commutes identically with $\hat{W}_0$. At $\theta = \pi/2$ ($\widetilde{U}_{\pi/2} = \hat{X}_c$), the quasi-energy bands flatten ($v_B = 0$) and the Floquet operator becomes involutory [$U^2(\pi/2) = I$], confining the walker to a localized period-2 breathing mode between $x = 0$ and $x = \pm 1 \pmod N$ whose forward components cancel exactly in Eq.~\eqref{eq:Flocal_scalar_exact}. Non-trivial spatial spreading of $F_{\mathrm{local}}(x, t)$ thus requires dispersive spin-momentum coupling ($0 < \theta < \pi/2$).

For generic coin angles $0 < \theta < \pi/2$, spin-momentum coupling induces genuine dispersive spreading. In the thermodynamic limit $N \to \infty$ (and identically for $|x| + t < N$), Eq.~\eqref{eq:Gxt_fourier} becomes $G(x, t) = \int_{-\pi}^{\pi} \frac{dq}{2\pi} e^{i q x} U_q^t(\theta)$. Destructive interference between the two Floquet branches enforces $G(x, t) = 0$ for odd $x + t$, whereas for even $x + t$ the elements of $G(x, t)$ reduce to real cosine integrals (Appendix~\ref{app:integral_details}):
\begin{align}
    G_{00}(x, t) &= \int_{-\pi}^{\pi} \frac{dq}{2\pi} \left( 1 + \frac{\cos\theta\cos q}{\cos\alpha(q)} \right) \cos\!\left[ q x - \alpha(q) t \right], \label{eq:G00_int} \\
    G_{01}(x, t) &= \int_{-\pi}^{\pi} \frac{dq}{2\pi} \frac{\sin\theta}{\cos\alpha(q)} \cos\!\left[ q (x - 1) - \alpha(q) t \right], \label{eq:G01_int} \\
    G_{10}(x, t) &= \int_{-\pi}^{\pi} \frac{dq}{2\pi} \frac{\sin\theta}{\cos\alpha(q)} \cos\!\left[ q (x + 1) - \alpha(q) t \right], \label{eq:G10_int} \\
    G_{11}(x, t) &= \int_{-\pi}^{\pi} \frac{dq}{2\pi} \left( 1 - \frac{\cos\theta\cos q}{\cos\alpha(q)} \right) \cos\!\left[ q x - \alpha(q) t \right]. \label{eq:G11_int}
\end{align}
These satisfy the spatial-inversion dualities $G_{11}(x, t) = (-1)^t G_{00}(-x, t)$ and $G_{01}(x, t) = (-1)^{t+1} G_{10}(-x, t)$, implying $P_\pm(-x, t) = P_\mp(x, t)$ and $\mathcal{C}_{+-}(-x, t) = -\mathcal{C}_{+-}(x, t)$. In terms of $G_{ij}(x, t)$, the scalar building blocks of Eq.~\eqref{eq:Flocal_scalar_exact} read
\begin{equation}\label{eq:Ppm_Gij}
    \begin{split}
        P_{\pm}(x, t) & = \frac{1}{2} \bigg\{ \big[ G_{00}(x, t) \pm G_{01}(x, t) \big]^2  \\
        & \qquad\quad + \big[ G_{10}(x, t) \pm G_{11}(x, t) \big]^2 \bigg\}
    \end{split}
\end{equation}
and 
\begin{equation}\label{eq:Cpm_Gij}
    \mathcal{C}_{+-}(x, t) = \frac{1}{2}\big[ G_{00}^2(x, t) - G_{01}^2(x, t) + G_{10}^2(x, t) - G_{11}^2(x, t) \big].
\end{equation}

In the long-time regime ($t \gg 1$), Eqs.~\eqref{eq:G00_int}--\eqref{eq:G11_int} are governed by the stationary points of $\Phi_v(q) \equiv v q - \alpha(q)$ along rays $v \equiv x / t$:
\begin{equation}
    \Phi_v'(q) = v - v_g(q), \quad v_g(q) = \frac{\cos\theta\cos q}{\cos\alpha(q)},
\label{eq:Phiv_d1}
\end{equation}
with $\Phi_v''(q) = -\alpha''(q) = \cos\theta\sin^2\theta\sin q / \cos^3\alpha(q)$. The group velocity is bounded by $|v_g(q)| \le \cos\theta$, defining the ballistic front velocity
\begin{equation}
    v_B(\theta) \equiv \max_{q \in [-\pi, \pi]} |v_g(q)| = \cos\theta.
\label{eq:vB_def}
\end{equation}
Strictly inside the light cone ($|v| < v_B$), the condition $v_g(q_s) = v$ yields two isolated real saddle points $\pm q_s$ ($q_s \in (0, \pi)$) obeying $\cos q_s = v\tan\theta/\sqrt{1 - v^2}$ and $\cos\alpha(q_s) = \sin\theta/\sqrt{1 - v^2}$, where $\Phi_v''(q_s) = (1 - v^2)\sqrt{v_B^2 - v^2}/\sin\theta > 0$. Stationary-phase integration (Appendix~\ref{app:asymptotics_bulk}) gives $G_{ij} \sim t^{-1/2}$, so $P_\pm, \mathcal{C}_{+-} \sim t^{-1}$. Averaging over fast lattice oscillations yields the smooth bulk envelopes on even $x + t$ sites:
\begin{eqnarray}\label{eq:Ppm_asymptotic}
    \overline{P_\pm}(x, t) &\simeq& \frac{2\sin\theta\,(1 \pm v\tan\theta)}{\pi t (1 - v^2)\sqrt{v_B^2 - v^2}}, \\
    \overline{\mathcal{C}_{+-}}(x, t) &\simeq& \frac{2v\sin\theta}{\pi t (1 - v^2)\sqrt{v_B^2 - v^2}}.
\end{eqnarray}
Consequently, the four-point interference contribution $\Delta F_{\mathrm{int}}(x, t) \equiv P_+^2 - 2P_-P_+ - \mathcal{C}_{+-}^2 \sim t^{-2}$ is subleading, and the bulk OTOC envelope is governed by $\overline{P_-}(x, t)$:
\begin{equation}
    \overline{F_{\mathrm{local}}}(x, t) \simeq \overline{P_-}(x, t) = \frac{2\sin\theta\,(1 - v\tan\theta)}{\pi t (1 - v^2)\sqrt{v_B^2 - v^2}} \sim t^{-1}
\label{eq:Flocal_interior_asymptotic}
\end{equation}
for $|v| < v_B$ and even $x + t$, which exhibits a chiral wavefront asymmetry ratio
\begin{equation}
    \beta = \frac{\overline{F_{\mathrm{local}}}(-v t, t)}{\overline{F_{\mathrm{local}}}(+v t, t)} = \frac{1+v\tan{\theta}}{1-v\tan{\theta}}.
\label{eq:chiral_ratio_exact}
\end{equation}

Fig.~\ref{fig:fig1_lightcone} directly confirms these predictions for the balanced Hadamard walk ($\theta = \pi/4$) on a ring of $N = 401$ sites. In Fig.~\ref{fig:fig1_lightcone}~(a), $F_{\mathrm{local}}(x, t)$ resolves a sharp ballistic light cone bounded by $x = \pm v_B t$ with $v_B = 1/\sqrt{2} \approx 0.7071$ (cyan dashed lines), strictly inside the lattice causal horizon $x = \pm t$ (white dotted lines). Fig.~\ref{fig:fig1_lightcone}~(b) overlays the parameter-free envelope~\eqref{eq:Flocal_interior_asymptotic} at $t = 120$ (red dashed curve) onto the numerical cross sections ($t = 40, 80, 120$), accurately passing through the oscillatory bulk average and capturing the pronounced left-right chiral asymmetry. Physically, this bias arises because $\hat{W}_0 = \hat{Z}_c \otimes \ket{0}\bra{0}_w$ flips $\ket{+}_c$ to $\ket{-}_c$, steering the perturbed packet $\ket{\psi_\perp}$ preferentially toward $-x$ (since $\widetilde{U}_{\pi/4}\ket{-}_c = \ket{1}_c$ steps to $x = -1$ at $t = 1$).

To resolve the interplay between single-trajectory spreading and four-point interference, we write
\begin{equation}
    F_{\mathrm{local}}(x, t) = P_-(x, t) + \Delta F_{\mathrm{int}}(x, t),
\label{eq:Flocal_split_Delta}
\end{equation}
with $\Delta F_{\mathrm{int}}(x, t) \equiv P_+^2(x, t) - 2 P_-(x, t) P_+(x, t) - \mathcal{C}_{+-}^2(x, t)$.
As shown in Fig.~\ref{fig:fig2_hierarchy}~(a) at short time $t = 12$, $\Delta F_{\mathrm{int}}(x, t)$ is comparable in magnitude to $P_-(x, t)$: near the right-moving peak ($x \approx +8$), the echo term $P_+^2$ lifts $F_{\mathrm{local}}$ above $P_-$, whereas on the left ($x < 0$) the negative cross terms suppress $F_{\mathrm{local}}$ below $P_-$. At long times, however, $\Delta F_{\mathrm{int}}$ decays one full power of $t$ faster. At the origin $x = 0$, the exact dualities $P_+(0, t) = P_-(0, t)$ and $\mathcal{C}_{+-}(0, t) = 0$ reduce Eq.~\eqref{eq:Flocal_split_Delta} to $\Delta F_{\mathrm{int}}(0, t) = -P_-^2(0, t)$. For even $t$ at $\theta = \pi/4$, the stationary-phase oscillations at $q_s = \pi/2$ cancel identically via $P_-(0, t) = G_{00}^2(0, t) + G_{10}^2(0, t)$, yielding oscillation-free asymptotic decay laws:
\begin{equation}
P_-(0, t) \simeq \frac{2}{\pi t} \sim t^{-1},
\label{eq:Pminus_origin_asy}
\end{equation}
and
\begin{equation}
    \left| \Delta F_{\mathrm{int}}(0, t) \right| = P_-^2(0, t) \simeq \frac{4}{\pi^2 t^2} \sim t^{-2}.
\end{equation}
Fig.~\ref{fig:fig2_hierarchy}~(b) demonstrates that the numerical data up to $t_{\max} = 180$ converge tightly onto these parameter-free $t^{-1}$ and $t^{-2}$ lines over nearly two decades of time.

\section{Light-cone wavefronts and Airy caustics}
\label{sec:caustics_evanescent}

The bulk stationary-phase envelope~\eqref{eq:Flocal_interior_asymptotic} breaks down as $|v| \to v_B^-$, where the $(v_B^2 - v^2)^{-1/2}$ divergence signals the coalescence of the saddle pair $\pm q_s$ at the dispersion inflection momenta $q = 0$ and $q = \pm\pi$ ($\Phi_v'' = 0$). Resolving the dynamics across the ballistic boundary $x = \pm v_B t$ requires retaining cubic dispersion curvature, which regularizes this divergence into $\mathrm{Ai}^2$ fold caustics over a $\Delta(t) \propto t^{1/3}$ wavefront zone and governs the crossover into the supersonic evanescent tail ($v_B t < |x| \le t$). Because these caustic peaks decay as $\sim t^{-2/3}$—slower than the $\mathcal{O}(t^{-1})$ interior bulk—they carry the dominant long-time weight of $F_{\mathrm{local}}(x, t)$ and define the optimal signal-to-noise window for tracking operator spreading in finite-coherence experiments.

\begin{figure}
    \centering
    \includegraphics[width=0.96\linewidth]{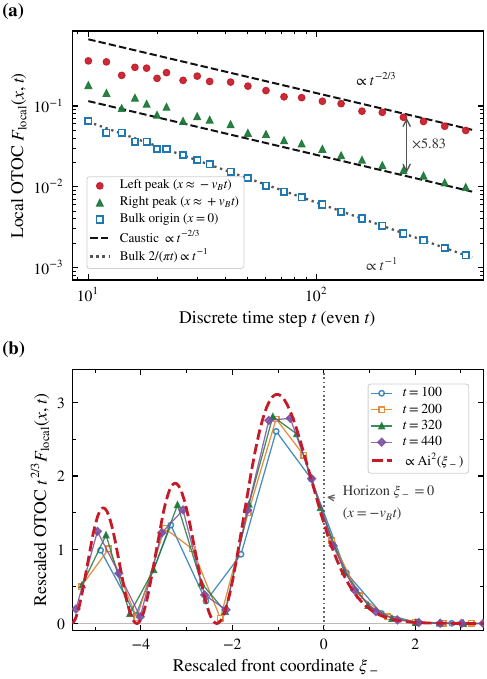}
    \caption{Universal dynamical scaling regimes and Airy caustic data collapse of $F_{\mathrm{local}}(x, t)$ for $\theta = \pi/4$ on a ring of $N = 1001$ sites up to $t_{\max} = 450$. (a) Log-log plot comparing the left-moving wavefront peak $\max_{x<0} F_{\mathrm{local}}(x, t)$ (red circles), the right-moving peak $\max_{x>0} F_{\mathrm{local}}(x, t)$ (green triangles), and the origin value $F_{\mathrm{local}}(0, t)$ (blue squares) against the parameter-free predictions $\propto t^{-2/3}$ [Eq.~\eqref{eq:Airy_even_lattice_exact}, black dashed lines] and $2/(\pi t) \propto t^{-1}$ [Eq.~\eqref{eq:Pminus_origin_asy}, gray dotted line]. (b) Rescaled profiles $t^{2/3} F_{\mathrm{local}}(x, t)$ (even $x + t$ sites) versus $\xi_- = (-x - v_B t)/\Delta(t)$ near $x \approx -v_B t$ at $t = 100, 200, 320,$ and $440$, collapsing onto the parameter-free Airy caustic law [Eq.~\eqref{eq:Airy_even_lattice_exact}, red dashed curve].}
    \label{fig:fig3_scaling}
\end{figure}

\begin{figure}
    \centering
    \includegraphics[width=0.96\linewidth]{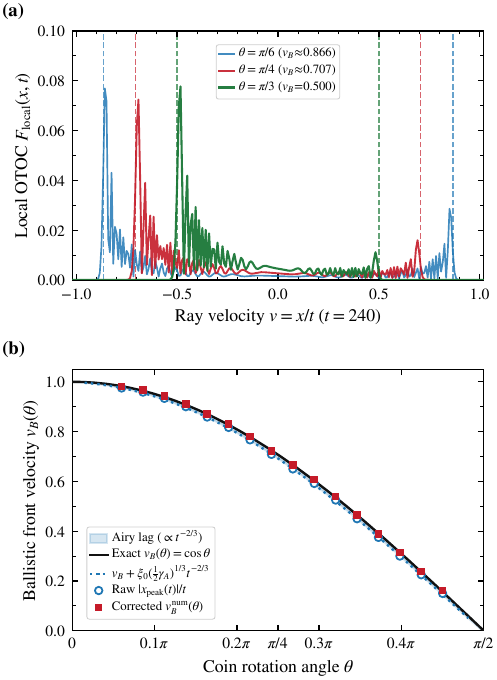}
    \caption{Coherent control of the local-OTOC light cone and ballistic front velocity $v_B(\theta)$ via the coin angle $\theta$ on a ring of $N = 601$ sites at $t = 240$. (a) Spatial OTOC profiles (even $x + t$ sites) versus $v = x / t$ for $\theta = \pi/6$ (blue), $\pi/4$ (red), and $\pi/3$ (green), with vertical dashed lines marking $v = \pm\cos\theta$. (b) Extracted front velocity across $\theta \in (0, \pi/2)$. Raw apparent peak velocities $v_{\mathrm{app}}(\theta, t) = |x_{\mathrm{peak}}(t)|/t$ (blue open circles) follow the analytical Airy-lagged curve~\eqref{eq:v_app_airy_lag} (blue dotted) with no fitting parameters; subtracting this $\mathcal{O}(t^{-2/3})$ shift collapses the corrected velocities $v_B^{\mathrm{num}}(\theta)$ (red solid squares) onto $v_B(\theta) = \cos\theta$ (black solid curve).}
    \label{fig:fig4_coin_tuning}
\end{figure}

As $v \to \pm v_B$, the isolated interior saddles coalesce at $q_c = 0$ ($+v_B$) or $q_c = \pi$ ($-v_B$), where $\Phi_v''(q_c) = 0$ causes the bulk stationary-phase envelope~\eqref{eq:Flocal_interior_asymptotic} to diverge. Across these fold caustics, the dynamics is governed by the cubic dispersion curvature $\gamma_A(\theta) \equiv |\Phi_{v_B}'''(q_c)| = \cos\theta\sin^2\theta = v_B(1 - v_B^2)$, which sets the characteristic sub-ballistic caustic width $\Delta(t)$ and dimensionless front coordinates $\xi_\pm(x, t)$:
\begin{equation}
    \Delta(t) \equiv \left( \frac{\gamma_A(\theta)\, t}{2} \right)^{1/3} = \left( \frac{\cos\theta\sin^2\theta}{2}\, t \right)^{1/3},
\label{eq:Delta_t_def}
\end{equation}
\begin{equation}
    \xi_\pm(x, t) \equiv \frac{\pm x - v_B t}{\Delta(t)}.
\end{equation}
Uniform Airy asymptotics~\cite{Chester1957,Wong2001} yields $G_{ij} \sim \mathcal{O}(t^{-1/3})\mathrm{Ai}(\xi_\pm)$. Substituting this into Eqs.~\eqref{eq:Ppm_Gij} and~\eqref{eq:Flocal_scalar_exact} gives the parameter-free scaling law across the right ($+$) and left ($-$) wavefronts (for even $x + t$):
\begin{equation}\label{eq:Airy_even_lattice_exact}
    \begin{split}
        F_{\mathrm{local}}^{\mathrm{(even)}}(x \approx \pm v_B t, t) \simeq P_-(x, t) \\
       \simeq 2(1 \mp \sin\theta) \left[ \frac{2}{\gamma_A(\theta)} \right]^{2/3} t^{-2/3} \mathrm{Ai}^2(\xi_\pm).
    \end{split}
\end{equation}
This result establishes a clear temporal scaling hierarchy between the light-cone boundary and the interior bulk: whereas the interior bulk ($|x| < v_B t$) decays as $\mathcal{O}(t^{-1})$ with $\mathcal{O}(t^{-2})$ four-point interference corrections, both the leading wavefront amplitude and its four-point correction are elevated by a factor of $t^{1/3}$ along the caustics ($|x| \approx v_B t$), scaling as $\mathcal{O}(t^{-2/3})$ and $\mathcal{O}(t^{-4/3})$, respectively. Consequently, the caustic peaks separate dynamically from the $\mathcal{O}(t^{-1})$ bulk—gaining a relative prominence of $\propto t^{1/3}$—while broadening sub-ballistically over the spatial scale $\Delta(t) \propto t^{1/3}$.

Outside the ballistic light cone ($v_B < |v| \le 1$), no real stationary points exist, and the scaling crosses over from algebraic to exponential suppression. In the deep supersonic regime, deforming the contour to an imaginary saddle $q_s = i\kappa_s$ produces pure exponential large-deviation decay. In the near-horizon supersonic crossover ($\Delta(t) \ll |x| - v_B t \ll v_B t$), matching the large-argument asymptotics of Eq.~\eqref{eq:Airy_even_lattice_exact} [$\mathrm{Ai}(\xi) \sim \xi^{-1/4}\exp(-\frac{2}{3}\xi^{3/2})$] yields stretched-exponential decay governed by the same $\Delta(t) \propto t^{1/3}$ scale (for even $x + t$):
\begin{equation}
    \begin{split}
        F_{\mathrm{local}}(x, t) & \simeq \frac{1 \mp \sin\theta}{2\pi \Delta^{3/2}(t)(|x| - v_B t)^{1/2}} \\ 
        & \qquad \times \exp\!\left[ -\frac{4}{3} \left( \frac{|x| - v_B t}{\Delta(t)} \right)^{3/2} \right],
    \end{split}
\label{eq:Flocal_outside_exp}
\end{equation}
before $F_{\mathrm{local}}(x, t)$ vanishes identically outside the strict lattice causal horizon $|x| > t$ (for $t < N/2$).

Fig.~\ref{fig:fig3_scaling} tests these predictions on a larger ring ($N = 1001$, $t_{\max} = 450$). In Fig.~\ref{fig:fig3_scaling}~(a), both wavefront maxima follow the exact $\mathcal{O}(t^{-2/3})$ scaling with rescaled peak heights $3.110$ (left) and $0.534$ (right) evaluated at the primary Airy maximum $\xi_0 \approx -1.0188$, maintaining the constant chiral separation 
\begin{equation}
    \beta = \lim_{v\to v_{B}^{-}}\frac{1+v\tan{\theta}}{1-v\tan{\theta}} = \frac{1+\sin{\theta}}{1-\sin{\theta}}\approx 5.83
\end{equation}
over nearly two decades of time, in sharp contrast to the $\mathcal{O}(t^{-1})$ bulk decay at $x = 0$. In Fig.~\ref{fig:fig3_scaling}(b), rescaling the spatial profiles at $t = 100, 200, 320,$ and $440$ by $t^{2/3}$ versus $\xi_-$ collapses all numerical curves onto the single parameter-free Airy profile~\eqref{eq:Airy_even_lattice_exact} (red dashed curve), seamlessly unifying the oscillatory bulk fringes ($\xi_- < 0$), the caustic peak ($\xi_- \approx \xi_0$), and the stretched-exponential supersonic tail ($\xi_- > 0$).

Beyond the fixed Hadamard point ($\theta = \pi/4$) analyzed in Fig.~\ref{fig:fig3_scaling}, the coin angle $\theta \in (0, \pi/2)$ provides a direct experimental knob to tune all key parameters governing the regional scaling laws—namely the front velocity $v_B(\theta) = \cos\theta$, the caustic curvature $\gamma_A(\theta) = \cos\theta\sin^2\theta$, and the chiral contrast. Fig.~\ref{fig:fig4_coin_tuning}(a) shows $F_{\mathrm{local}}(x, t)$ at $t = 240$ versus ray velocity $v = x/t$ for $\theta = \pi/6, \pi/4,$ and $\pi/3$. As $\theta$ increases, the ballistic horizons $v = \pm\cos\theta$ contract inward ($0.866 \to 0.707 \to 0.500$), the normalized caustic width $\Delta(t)/t$ broadens in accordance with Eq.~\eqref{eq:Delta_t_def}, and the chiral amplification factor $(1 + \sin\theta)/(1 - \sin\theta)$ grows rapidly ($3.00 \to 5.83 \to 13.93$).

Crucially, the Airy caustic scaling established in Fig.~\ref{fig:fig3_scaling} directly dictates how $v_B(\theta)$ must be extracted at finite evolution times. Evaluating the front speed at $t = 240$ from the dominant left-moving peak $x_{\mathrm{peak}}(t) = \arg\max_{x<0} F_{\mathrm{local}}(x, t)$ reveals a systematic downward offset of the raw apparent velocity $v_{\mathrm{app}}(\theta, t) \equiv |x_{\mathrm{peak}}(t)|/t$ below $\cos\theta$ [blue open circles in Fig.~\ref{fig:fig4_coin_tuning}(b)]. Because the universal Airy maximum $\xi_0 \approx -1.0188$ from Eq.~\eqref{eq:Airy_even_lattice_exact} sits strictly inside the geometric horizon, $|x_{\mathrm{peak}}(t)|$ trails $v_B(\theta)t$ by $|\xi_0|\Delta(t) \propto t^{1/3}$ whenever $v_B(\theta)t \gg \Delta(t)$, translating the sub-ballistic caustic broadening into an $\mathcal{O}(t^{-2/3})$ velocity lag:
\begin{equation}
    v_{\mathrm{app}}(\theta, t) \equiv \frac{|x_{\mathrm{peak}}(t)|}{t} \simeq v_B(\theta) + \xi_0 \left[ \frac{1}{2} \gamma_A(\theta) \right]^{1/3} t^{-2/3}.
\label{eq:v_app_airy_lag}
\end{equation}
As shown in Fig.~\ref{fig:fig4_coin_tuning}(b), Eq.~\eqref{eq:v_app_airy_lag} (blue dotted curve) reproduces this angle-dependent finite-time offset without adjustable parameters; subtracting the analytical $\mathcal{O}(t^{-2/3})$ caustic shift collapses the corrected numerical velocities $v_B^{\mathrm{num}}(\theta)$ (red solid squares) onto the exact dispersion law $v_B(\theta) = \cos\theta$ up to the two-site sublattice resolution $\delta v = 2/t$.

\section{Conclusion and Outlook}
\label{sec:conclusion}

We have obtained an exact real-space decomposition and long-time asymptotic theory for local operator spreading in one-dimensional discrete-time quantum walks, tracked through the single-site out-of-time-ordered correlator $F_{\mathrm{local}}(x, t)$. For involutory Pauli coin perturbations, the four-point correlator reduces exactly to a closed-form combination of three forward-evolved single-particle quantities: the unperturbed and perturbed trajectory densities $P_\pm(x, t)$ and their inter-trajectory coherence $\mathcal{C}_{+-}(x, t)$. While four-point echo interference $\Delta F_{\mathrm{int}}(x, t)$ shapes short-time spatial oscillations, dispersive wave-packet spreading enforces a clear long-time hierarchy in which $\Delta F_{\mathrm{int}}$ decays twice as fast as the single-particle envelope—leaving the perturbed density $P_-(x, t)$ to govern asymptotic operator spreading throughout and along the causal cone.

Momentum-space saddle-point analysis around the Floquet dispersion inflection points $q_c = 0, \pi$ classifies the resulting space-time profile across the tunable ballistic horizon $v_B(\theta) = \cos\theta$. Isolated interior saddles produce an oscillatory $\mathcal{O}(t^{-1})$ bulk with $\mathcal{O}(t^{-2})$ four-point corrections, whereas saddle coalescence at $|x| \approx v_B t$ enhances both contributions by $t^{1/3}$, forming $\mathcal{O}(t^{-2/3})$ $\mathrm{Ai}^2$ fold caustics that broaden sub-ballistically as $t^{1/3}$ before giving way to near-horizon stretched-exponential and deep-supersonic exponential suppression within $|x| \le t$. Furthermore, preparing a transversely polarized coin state $\ket{\pm}_c$ breaks spatial parity in the perturbed trajectory despite reflection-symmetric walk dynamics, locking opposite wavefront intensities to the chiral ratio $(1 + \sin\theta)/(1 - \sin\theta)$. Tuning the coin angle $\theta \in (0, \pi/2)$ continuously controls $v_B(\theta)$, the cubic dispersion curvature, and this chiral contrast, while accounting for the inward $\mathcal{O}(t^{1/3})$ offset of the primary Airy maximum removes the systematic $\mathcal{O}(t^{-2/3})$ apparent-velocity lag in finite-time front measurements without fitting parameters.

Because our scalar reduction expresses $F_{\mathrm{local}}(x, t)$ entirely through two forward-evolved states $\ket{\psi_\pm}$, it bypasses backward time-reversal operations ($\hat{U}^\dagger$); combined with the slow $\mathcal{O}(t^{-2/3})$ decay of the dominant chiral caustic, this makes the predicted wavefront scaling directly measurable within finite coherence times across photonic, trapped-ion, cold-atom, and superconducting quantum-walk platforms. More broadly, this propagator-based approach provides a natural starting point for examining how static disorder or decoherence arrests $\mathcal{O}(t^{-2/3})$ Airy fronts~\cite{Crespi2013,Vakulchyk2017}, how caustic scaling reorganizes across topological phase boundaries in split-step walks~\cite{Kitagawa2010,Asboth2012} and non-unitary $\mathcal{PT}$-symmetric Floquet dynamics~\cite{Xiao2017,Xiao2017PRL}, and how interparticle interactions~\cite{Preiss2015} drive the crossover from dispersive single-particle caustics to many-body chaotic operator scrambling~\cite{Nahum2018prx,Khemani2018prb}.

\begin{acknowledgments}
  K.C. was funded by the National Natural Science Foundation of China (Grants No.~12605047), Basic Research Program of Jiangsu (Grant No.~BK20250886) and Basic Research Program of Yangzhou (Grant No.~YZ2025132). J.W. was supported by the National Natural Science Foundation of China (Grant No. 11875047).
\end{acknowledgments}

\appendix

\section{Spectral-Projector Derivation of the $t$-Step Floquet Block}
\label{app:spectral_decomp}

Under the discrete Fourier convention \eqref{eq:fourier_basis} with $\omega = e^{2\pi i / N}$ and $q_k = 2\pi k / N$, the real-space overlap is $\braket{n | \tilde{k}}_w = e^{i q_k n}/\sqrt{N}$, so that $\ket{n}_w = N^{-1/2}\sum_{k=0}^{N-1} e^{-i q_k n}\ket{\tilde{k}}_w$. The lattice translation operators act diagonally on the quasi-momentum basis as $\mathcal{U}\ket{\tilde{k}}_w = \omega^{-k}\ket{\tilde{k}}_w = e^{-i q_k}\ket{\tilde{k}}_w$ and $\mathcal{U}^\dagger\ket{\tilde{k}}_w = e^{i q_k}\ket{\tilde{k}}_w$. Consequently, the single-step Floquet operator \eqref{eq:U_step} decomposes across decoupled momentum sectors as
\begin{equation}
U(\theta) = \sum_{k=0}^{N-1} U_k(\theta) \otimes \ket{\tilde{k}}\bra{\tilde{k}}_w \cong \bigoplus_{k=0}^{N-1} U_k(\theta),
\label{eq:U_direct_sum}
\end{equation}
where the conditional shift reduces within the $k$-th sector to $S_k = \mathrm{diag}(e^{-i q_k}, e^{i q_k}) = e^{-i q_k \hat{Z}_c}$, yielding $U_k(\theta) = S_k \widetilde{U}_\theta$ in Eq. \eqref{eq:Uk_block}.

From Eq. \eqref{eq:Uk_block}, one finds $\mathrm{Tr}[U_k(\theta)] = -2i \cos\theta \sin q_k$ and $\det[U_k(\theta)] = -1$, so that the characteristic equation $\det[U_k(\theta) - \lambda I_c] = 0$ takes the form $\lambda^2 + (2i \cos\theta \sin q_k)\lambda - 1 = 0$. Substituting the dispersion angle $\alpha_k$ defined in Eq. \eqref{eq:alpha_def} gives the two unimodular eigenvalues
\begin{equation}
\lambda_k^+ = e^{-i\alpha_k}, \qquad \lambda_k^- = -e^{i\alpha_k} = e^{-i(\pi - \alpha_k)}.
\label{eq:eigenvalues}
\end{equation}

For $\theta \in (0, \pi/2]$, $\cos\alpha_k \ge \sin\theta > 0$ throughout the Brillouin zone. Separating the trace part of $U_k(\theta)$ yields
\begin{equation}
U_k(\theta) = -i\sin\alpha_k \, I_c + \cos\alpha_k \, \hat{h}_k,
\label{eq:Uk_pauli_decomp}
\end{equation}
where $\hat{h}_k$ in Eq. \eqref{eq:hk_def} admits the explicit Pauli representation
\begin{equation}
\hat{h}_k = \frac{\sin\theta\cos q_k \, \hat{X}_c + \sin\theta\sin q_k \, \hat{Y}_c + \cos\theta\cos q_k \, \hat{Z}_c}{\cos\alpha_k}.
\label{eq:hk_pauli_app}
\end{equation}
Because $\mathrm{Tr}(\hat{h}_k) = 0$ and $\det(\hat{h}_k) = -1$, $\hat{h}_k$ is involutory ($\hat{h}_k^2 = I_c$) and defines a pair of orthogonal spectral projectors $P_k^\pm = (I_c \pm \hat{h}_k)/2$ obeying $(P_k^\pm)^2 = P_k^\pm$, $P_k^+ P_k^- = 0$, and $P_k^+ + P_k^- = I_c$. Writing $I_c = P_k^+ + P_k^-$ and $\hat{h}_k = P_k^+ - P_k^-$ in Eq. \eqref{eq:Uk_pauli_decomp} diagonalizes the block as $U_k(\theta) = \lambda_k^+ P_k^+ + \lambda_k^- P_k^-$, from which raising to any integer power $t \in \mathbb{Z}$ immediately yields Eq. \eqref{eq:Ukt_closed}.

\section{Exact Coin-Space Reduction of the Local OTOC}
\label{app:otoc_decomp}

In terms of the real-space propagator $G(x,t) = {}_w\!\bra{x}U^t(\theta)\ket{0}_w$, the reality of $U(\theta)$ in the computational basis implies $G(x,t) \in \mathbb{R}^{2\times 2}$, so $M(x,t) \equiv G^\dagger(x,t)G(x,t) = G^T(x,t)G(x,t)$ is real symmetric. Acting with the site projector $\hat{O}_x = I_c \otimes \ket{x}\bra{x}_w$ on the forward-evolved initial state $\ket{\psi_0} = \ket{+}_c \otimes \ket{0}_w$ selects the amplitude at site $x$:
\begin{equation}
    \hat{O}_x U^t(\theta)\ket{\psi_0} = \left[G(x,t)\ket{+}_c\right]\otimes\ket{x}_w.
\label{eq:app_forward_proj}
\end{equation}
Evolving this projected state backward by $U^{-t}(\theta)$ and then applying $\hat{\Pi}_0 = I_c \otimes \ket{0}\bra{0}_w$, we use ${}_w\!\bra{0}U^{-t}(\theta)\ket{x}_w = G^\dagger(x,t)$ to obtain
\begin{align}
    \hat{\Pi}_0\hat{O}_x(t)\ket{\psi_0}
    &= \hat{\Pi}_0 U^{-t}(\theta)\left(\left[G(x,t)\ket{+}_c\right]\otimes\ket{x}_w\right) \nonumber\\
    &= \left[G^\dagger(x,t)G(x,t)\ket{+}_c\right]\otimes\ket{0}_w \nonumber\\
    &= \left[M(x,t)\ket{+}_c\right]\otimes\ket{0}_w.
\label{eq:app_origin_proj}
\end{align}
Since $\hat{W}_0 = \hat{Z}_c \otimes \ket{0}\bra{0}_w = (\hat{Z}_c \otimes I_w)\hat{\Pi}_0$, it follows immediately that
\begin{equation}
    \hat{W}_0\hat{O}_x(t)\ket{\psi_0} = \left[\hat{Z}_c M(x,t)\ket{+}_c\right]\otimes\ket{0}_w.
\label{eq:app_W_proj}
\end{equation}

Replacing $\ket{+}_c$ by $\ket{-}_c$ in Eqs.~\eqref{eq:app_forward_proj} and~\eqref{eq:app_origin_proj} gives the corresponding expressions for $\ket{\psi_\perp} = \ket{-}_c \otimes \ket{0}_w$. The three terms in Eq.~\eqref{eq:Flocal_three_terms} therefore reduce directly to coin-space matrix elements of $M(x,t)$:
\begin{align}
    \bra{\psi_\perp}\hat{O}_x(t)\ket{\psi_\perp} &= \bra{-}_c M(x,t)\ket{-}_c, \\
    \bra{\psi_0}\hat{O}_x(t)\hat{\Pi}_0\hat{O}_x(t)\ket{\psi_0} &= \bra{+}_c M^2(x,t)\ket{+}_c, \\
    \bra{\psi_\perp}\hat{O}_x(t)\hat{W}_0\hat{O}_x(t)\ket{\psi_0} &= \bra{-}_c M(x,t)\hat{Z}_c M(x,t)\ket{+}_c,
\end{align}
which combine into
\begin{equation}
\begin{split}
    F_{\mathrm{local}}(x,t) &= \bra{-}_c M(x,t)\ket{-}_c + \bra{+}_c M^2(x,t)\ket{+}_c \\
    &\quad - 2\,\mathrm{Re}\bra{-}_c M(x,t)\hat{Z}_c M(x,t)\ket{+}_c.
\end{split}
\label{eq:Flocal_M_matrix}
\end{equation}

Because $M(x,t)$ is real symmetric and $\ket{\pm}_c$ have real coefficients, $\mathcal{C}_{+-}(x,t) = \bra{-}_c M(x,t)\ket{+}_c$ is strictly real for all $N$, $\theta$, and $t$. In the ordered basis $\{\ket{+}_c, \ket{-}_c\}$, $M(x,t)$ and $\hat{Z}_c$ take the matrix forms
\begin{equation}
    M(x,t) = \begin{pmatrix} P_+(x,t) & \mathcal{C}_{+-}(x,t) \\ \mathcal{C}_{+-}(x,t) & P_-(x,t) \end{pmatrix}, \quad
    \hat{Z}_c = \begin{pmatrix} 0 & 1 \\ 1 & 0 \end{pmatrix},
\end{equation}
from which
\begin{align}
    \bra{+}_c M^2(x,t)\ket{+}_c &= P_+^2(x,t) + \mathcal{C}_{+-}^2(x,t), \\
    \bra{-}_c M(x,t)\hat{Z}_c M(x,t)\ket{+}_c &= P_-(x,t)P_+(x,t) + \mathcal{C}_{+-}^2(x,t).
\end{align}
Substituting these relations into Eq.~\eqref{eq:Flocal_M_matrix} yields Eq.~\eqref{eq:Flocal_scalar_exact}.

To express $\mathcal{C}_{+-}(x,t)$ solely in terms of forward arrival probabilities, we expand $\bra{-}_c M(x,t)\ket{+}_c$ in the computational basis $\{\ket{0}_c, \ket{1}_c\}$:
\begin{align}
    \mathcal{C}_{+-}(x,t) &= \frac{1}{2}\left[M_{00}(x,t) + M_{01}(x,t) - M_{10}(x,t) - M_{11}(x,t)\right] \nonumber\\
    &= \frac{1}{2}\left[P_0(x,t) - P_1(x,t)\right],
\label{eq:app_C_comp}
\end{align}
where $M_{01}(x,t) = M_{10}(x,t)$ by symmetry and $P_s(x,t) \equiv \bra{s}_c M(x,t)\ket{s}_c = \|G(x,t)\ket{s}_c\|^2$ ($s \in \{0,1\}$). Eliminating $P_1(x,t)$ via $\operatorname{Tr}[M(x,t)] = P_0(x,t) + P_1(x,t) = P_+(x,t) + P_-(x,t)$ gives
\begin{equation}
    \mathcal{C}_{+-}(x,t) = P_0(x,t) - \frac{1}{2}\left[P_+(x,t) + P_-(x,t)\right],
\end{equation}
allowing $F_{\mathrm{local}}(x,t)$ to be reconstructed from the forward-evolved site densities of the three initial coin states $\ket{+}_c$, $\ket{-}_c$, and $\ket{0}_c$.

\section{Proofs for the Marginal Vanishing Theorems}
\label{app:marginal_proofs}

At $\theta = 0$, $\widetilde{U}_0 = \hat{Z}_c$ and $U_k(0) = \mathrm{diag}(e^{-iq_k}, -e^{iq_k})$. Because the one-step evolution translates each computational coin state without mixing them, $\hat{O}_x(t) = U^{-t}(0)\hat{O}_x U^t(0)$ remains diagonal in the computational coin basis for all $N$, $x$, and $t$, and therefore commutes with $\hat{W}_0 = \hat{Z}_c \otimes \ket{0}\bra{0}_w$, giving $F_{\mathrm{local}}^{\theta=0}(x, t) = 0$. Explicitly, in the unwrapped window $1 \le t < N/2$, $G(x, t) = \mathrm{diag}[\delta_{x,t}, (-1)^t\delta_{x,-t}]$ and $M(x, t) = \mathrm{diag}(\delta_{x, t}, \delta_{x, -t})$, yielding $P_+(x, t) = P_-(x, t) = \frac{1}{2}(\delta_{x, t} + \delta_{x, -t})$ and $\mathcal{C}_{+-}(x, t) = \frac{1}{2}(\delta_{x, t} - \delta_{x, -t})$. Since $\delta_{x, t}\delta_{x, -t} = 0$, $P_+^2 = P_- P_+ = \mathcal{C}_{+-}^2 = \frac{1}{4}(\delta_{x, t} + \delta_{x, -t})$, which cancels identically in Eq.~\eqref{eq:Flocal_scalar_exact} [at $t = 0$, $M(x,0) = \delta_{x,0}I_c$ gives $\mathcal{C}_{+-}=0$ and $P_\pm = \delta_{x,0}$, which likewise cancels; the same holds whenever counterpropagating branches meet modulo $N$].

At $\theta = \pi/2$, the momentum-space Floquet block reads
\begin{equation}
U_k(\pi/2) = \begin{pmatrix} 0 & e^{-i q_k} \\ e^{i q_k} & 0 \end{pmatrix},
\label{eq:Uk_thetapi2}
\end{equation}
which satisfies $U_k^2(\pi/2) = I_c$. For even steps $t = 2m$, $G(x, 2m) = \delta_{x, 0} I_c$, giving $P_+ = P_- = \delta_{x, 0}$, $\mathcal{C}_{+-} = 0$, and $F_{\mathrm{local}}^{\theta=\pi/2}(x, 2m) = 0$. For odd steps $t = 2m + 1$ (with site labels understood modulo $N$), transforming Eq.~\eqref{eq:Uk_thetapi2} to real space yields $G_{01}(x) = \delta_{x, 1}$, $G_{10}(x) = \delta_{x, -1}$, and $G_{00} = G_{11} = 0$, so $M(x, 2m + 1) = \mathrm{diag}(\delta_{x, -1}, \delta_{x, 1})$. For $N > 2$, $\delta_{x,1}\delta_{x,-1}=0$, giving $P_+ = P_- = \frac{1}{2}(\delta_{x, 1} + \delta_{x, -1})$ and $\mathcal{C}_{+-}^2 = \frac{1}{4}(\delta_{x, 1} + \delta_{x, -1})$ [while for $N = 2$, $M(x, 2m+1) = \delta_{x,1} I_c$ with $\mathcal{C}_{+-} = 0$]; in either case, Eq.~\eqref{eq:Flocal_scalar_exact} yields $F_{\mathrm{local}}^{\theta=\pi/2}(x, 2m + 1) = 0$.

\section{Derivation of the Real-Space Propagator Integrals}
\label{app:integral_details}

For $0 < \theta < \pi/2$, taking the principal branch $\alpha(q) = \arcsin(\cos\theta\sin q) \in (-\pi/2, \pi/2)$ ensures $\cos\alpha(q) = \sqrt{1 - \cos^2\theta\sin^2 q} > 0$ across the Brillouin zone. In the thermodynamic limit $N \to \infty$ [and identically on a finite ring for centered coordinates $x \in (-\frac{N}{2}, \frac{N}{2}]$ satisfying $|x| + t < N$, where all nonzero winding images lie outside the causal cone], substituting Eq.~\eqref{eq:Ukt_closed} into $G(x, t) = \int_{-\pi}^\pi \frac{dq}{2\pi} e^{iqx} U_q^t(\theta)$ yields two spectral integrals with integrands $e^{i[qx - \alpha(q)t]}(I_c + \hat{h}_q)/2$ and $(-1)^t e^{i[qx + \alpha(q)t]}(I_c - \hat{h}_q)/2$. Shifting $q \to q - \pi$ in the second integral gives $\sin(q - \pi) = -\sin q$, $\cos(q - \pi) = -\cos q$, $e^{\mp i(q-\pi)} = -e^{\mp iq}$, $\alpha(q - \pi) = -\alpha(q)$, and $\cos\alpha(q - \pi) = \cos\alpha(q)$, so that $\hat{h}_{q - \pi} = -\hat{h}_q$ and $e^{i[(q-\pi)x + \alpha(q-\pi)t]} = (-1)^x e^{i[qx - \alpha(q)t]}$. By $2\pi$-periodicity, the second integral equals $(-1)^{x+t}$ times the first, yielding
\begin{equation}
G(x, t) = \frac{1 + (-1)^{x+t}}{2} \int_{-\pi}^{\pi} \frac{dq}{2\pi} \, e^{i[q x - \alpha(q)t]} \left( I_c + \hat{h}_q \right).
\end{equation}
Hence $G(x, t) = 0$ whenever $x + t$ is odd. For even $x + t$, inserting $\hat{h}_q$ from Eq.~\eqref{eq:hk_def} and absorbing the off-diagonal coin phases $e^{\mp iq}$ into the spatial plane wave via $e^{iqx} e^{\mp iq} = e^{iq(x \mp 1)}$ leaves real prefactors that are even under $q \to -q$, multiplied by $e^{i[q x' - \alpha(q)t]}$ ($x' \in \{x, x\mp 1\}$) whose phase is odd under $q \to -q$. Expanding into cosines and sines, all imaginary sine terms vanish by oddness on $[-\pi, \pi]$, directly yielding Eqs.~\eqref{eq:G00_int}--\eqref{eq:G11_int}.

Finally, substituting $q \to \pi - q$ into Eqs.~\eqref{eq:G00_int} and~\eqref{eq:G10_int} at $-x$ flips $\cos q \to -\cos q$ while preserving $\alpha(q)$ and $\cos\alpha(q)$, extracting parity factors $\cos(-\pi x + \Phi) = (-1)^x \cos\Phi$ and $\cos[\pi(1-x) + \Phi'] = (-1)^{x+1}\cos\Phi'$. Since $(-1)^x = (-1)^t$ whenever $x + t$ is even (and $G = 0$ otherwise), we obtain $G_{11}(x, t) = (-1)^t G_{00}(-x, t)$ and $G_{01}(x, t) = (-1)^{t+1} G_{10}(-x, t)$.

\section{Stationary-Phase Evaluation of Bulk Envelopes}
\label{app:asymptotics_bulk}

Strictly inside the ballistic cone ($|v| < v_B$ with $v_B - |v| \gg t^{-2/3}$), the two stationary points $\pm q_s$ [$q_s \in (0, \pi)$] of $\Phi_v(q) = vq - \alpha(q)$ are well separated. Because the integrands in Eqs.~\eqref{eq:G00_int}--\eqref{eq:G11_int} are even under $q \to -q$, both saddles contribute identically and each integral folds onto $(0, \pi)$ as $\int_{-\pi}^{\pi} \frac{dq}{2\pi}(\cdots) = \frac{1}{\pi}\int_{0}^{\pi} dq\,(\cdots)$. Writing the phases in Eqs.~\eqref{eq:G01_int} and~\eqref{eq:G10_int} at fixed $v = x/t$ as $q(x \mp 1) - \alpha(q)t = t\Phi_v(q) \mp q$, expanding $\Phi_v(q) \simeq \Phi_v(q_s) + \frac{1}{2}\Phi_v''(q_s)(q - q_s)^2$ around the unique saddle $q_s \in (0, \pi)$ [where $\Phi_v''(q_s) > 0$], and applying $\frac{1}{\pi}\int_{0}^{\pi} dq\, A(q) \cos[t\Phi_v(q) + \phi(q)] \simeq \sqrt{2 / [\pi t \Phi_v''(q_s)]}\, A(q_s) \cos[t\Phi_v(q_s) + \phi(q_s) + \pi/4]$ yields
\begin{align}
G_{00}(x, t) &\simeq K(v, t)\,(1 + v)\cos\Psi(x, t), \\
G_{11}(x, t) &\simeq K(v, t)\,(1 - v)\cos\Psi(x, t), \\
G_{01}(x, t) &\simeq K(v, t)\sqrt{1 - v^2}\cos[\Psi(x, t) - q_s], \\
G_{10}(x, t) &\simeq K(v, t)\sqrt{1 - v^2}\cos[\Psi(x, t) + q_s],
\end{align}
where $\Psi(x, t) = t\Phi_v(q_s) + \pi/4$, $K(v, t) = \sqrt{2 / [\pi t \Phi_v''(q_s)]}$, and we used $v_g(q_s) = v$ and $\sin\theta / \cos\alpha(q_s) = \sqrt{1 - v^2}$. Substituting these expressions into Eqs.~\eqref{eq:Ppm_Gij} and~\eqref{eq:Cpm_Gij} and averaging over the rapid lattice phase $\Psi(x, t)$ via $\overline{\cos^2(\Psi + \beta)} = 1/2$, $\overline{\cos\Psi\cos(\Psi \mp q_s)} = \frac{1}{2}\cos q_s = \frac{v\tan\theta}{2\sqrt{1-v^2}}$, and $\overline{\cos^2(\Psi + q_s) - \cos^2(\Psi - q_s)} = -\sin(2q_s)\,\overline{\sin(2\Psi)} = 0$ directly yields $\overline{P_\pm}(x, t) = K^2(v, t)(1 \pm v\tan\theta)$ and $\overline{\mathcal{C}_{+-}}(x, t) = v K^2(v, t)$, reproducing Eq.~\eqref{eq:Ppm_asymptotic}.

\section{Airy Caustics and Near-Horizon Supersonic Asymptotics}
\label{app:airy_caustics}

Near the right ballistic horizon $x \approx +v_B t$, only the coalescing saddle point $q_c = 0$ is stationary [since $\Phi_{+v_B}'(\pi) = 2v_B \neq 0$]. Because $\alpha(q)$ is odd, $\alpha''(0) = \alpha^{(4)}(0) = 0$, and expanding the phase around $q = 0$ gives $qx - \alpha(q)t = (x - v_B t)q + \frac{1}{6}\gamma_A(\theta)t q^3 + \mathcal{O}(t q^5)$ with $\gamma_A(\theta) = \cos\theta\sin^2\theta$. Rescaling $s = \Delta(t) q$ with $\Delta(t) = [\gamma_A(\theta)t/2]^{1/3}$ and $\xi_+ = (x - v_B t)/\Delta(t)$, and evaluating the smooth prefactors of Eqs.~\eqref{eq:G00_int}--\eqref{eq:G11_int} at $q = 0$ [where the off-diagonal shifts $\mp q \sim \mathcal{O}(t^{-1/3})$ contribute only subleading $\mathcal{O}(t^{-2/3})\mathrm{Ai}'(\xi_+)$ derivative corrections that vanish at $\xi_0$], the standard integral $\mathrm{Ai}(\xi) = \int_{-\infty}^{\infty} \frac{ds}{2\pi}\cos(\frac{1}{3}s^3 + \xi s)$ yields, for even $x + t$,
\begin{align}
G_{00}(x, t) &\simeq (1 + \cos\theta)\frac{\mathrm{Ai}(\xi_+)}{\Delta(t)}, \nonumber \\  
G_{11}(x, t) &\simeq (1 - \cos\theta)\frac{\mathrm{Ai}(\xi_+)}{\Delta(t)}, \nonumber \\
G_{01}(x, t) &\simeq G_{10}(x, t) \simeq \sin\theta\,\frac{\mathrm{Ai}(\xi_+)}{\Delta(t)}.
\end{align}
Near the left horizon $x \approx -v_B t$, expanding around $q = \pi + k$ gives $\alpha(\pi + k) \simeq -v_B k + \frac{1}{6}\gamma_A(\theta)k^3$; extracting $\cos(\pi x + \Theta) = (-1)^t\cos\Theta$ in $G_{00}, G_{11}$ versus $\cos[\pi(x \mp 1) + \Theta] = -(-1)^t\cos\Theta$ in $G_{01}, G_{10}$ exchanges $1 + \cos\theta \leftrightarrow 1 - \cos\theta$ and flips the relative sign of $G_{01}, G_{10}$ (consistent with the spatial-inversion duality $P_-(-x, t) = P_+(x, t)$). Inserting both sets of matrix elements into Eqs.~\eqref{eq:Ppm_Gij} and~\eqref{eq:Cpm_Gij} gives
\begin{align}
P_\pm(x \approx +v_B t, t) &\simeq \frac{2(1 \pm \sin\theta)}{\Delta^2(t)}\mathrm{Ai}^2(\xi_+), \nonumber \\
P_\pm(x \approx -v_B t, t) &\simeq \frac{2(1 \mp \sin\theta)}{\Delta^2(t)}\mathrm{Ai}^2(\xi_-),
\end{align}
together with $\mathcal{C}_{+-}(x \approx \pm v_B t, t) \simeq \pm 2\cos\theta\,\mathrm{Ai}^2(\xi_\pm)/\Delta^2(t)$. Hence $\Delta F_{\mathrm{int}} \simeq \pm 8(1 \pm \sin\theta)(\pm 2\sin\theta - 1)\mathrm{Ai}^4(\xi_\pm)/\Delta^4(t) \sim \mathcal{O}(t^{-4/3})$ is subleading, yielding Eq.~\eqref{eq:Airy_even_lattice_exact}.

As $\xi_\pm \to -\infty$, oscillation-averaging $\mathrm{Ai}^2(\xi_\pm)$ via $\overline{\mathrm{Ai}^2(-\eta)} \simeq (2\pi\sqrt{\eta})^{-1}$ matches Eq.~\eqref{eq:Airy_even_lattice_exact} identically onto the $|v| \to v_B^-$ limit of the bulk envelope~\eqref{eq:Flocal_interior_asymptotic}. Conversely, for $\xi_\pm \gg 1$ with $|x| - v_B t \ll t^{3/5}$ [so that the quintic phase remainder $\mathcal{O}(t q_s^5) \ll 1$], substituting $\mathrm{Ai}^2(\xi_\pm) \simeq (4\pi\xi_\pm^{1/2})^{-1}\exp(-\frac{4}{3}\xi_\pm^{3/2})$ into Eq.~\eqref{eq:Airy_even_lattice_exact} directly yields Eq.~\eqref{eq:Flocal_outside_exp}.

\bibliography{reference}
\end{document}